\documentclass[10pt,conference]{IEEEtran}
\IEEEoverridecommandlockouts
\usepackage[switch]{lineno}
\usepackage{graphicx}   
\usepackage{xcolor}     
\usepackage{amssymb}    
\usepackage{tikz}
\usetikzlibrary{arrows.meta,positioning,shapes.geometric,fit,backgrounds,calc}
\usepackage{pifont}     

\usepackage{url}
\usepackage{cite}
\usepackage{amsmath,amssymb,amsfonts}
\usepackage{graphicx}
\usepackage{textcomp}
\usepackage{xcolor}
\usepackage{ifthen}
\usepackage{algorithm}
\usepackage{listings}
\usepackage{algpseudocode}
\usepackage{booktabs}
\usepackage{colortbl}  
\def\BibTeX{{\rm B\kern-.05em{\sc i\kern-.025em b}\kern-.08em
    T\kern-.1667em\lower.7ex\hbox{E}\kern-.125emX}}

\lstdefinestyle{grammar}{
    basicstyle=\ttfamily\footnotesize
}

\usepackage[normalem]{ulem}

\DeclareRobustCommand{\added}[1]{#1}
\DeclareRobustCommand{\removed}[1]{\ifhmode\unskip\fi}
\DeclareRobustCommand{\replaced}[2]{\added{#1}}

\begin{document}

\title{Repairing Grammars for Parsing and Producing}

\author{\IEEEauthorblockN{Laura Plein, Neev Nirav Mehta\textsuperscript{*}, Alexi Turcotte}
\IEEEauthorblockA{\textit{CISPA Helmholtz Center for Information Security, *Volkswagen}\\
Saarbrücken, Germany \\
firstname.lastname@cispa.de}}



\maketitle

\begin{abstract}
Grammar-based software testing is a widely used technique to test systems with complex input formats, \textit{as long as a high-quality grammar is available.} 
In practice, grammars are difficult to write, and inferred grammars are rarely perfect:
grammars inferred from examples are often under-approximate, leading to poor coverage;
grammars inferred from code can be over-approximate, increasing the risk of generating invalid inputs;
finally, grammars generated from natural language specifications can be incomplete or incorrect.

In this work, we present a novel approach for automated grammar repair, predicated on a key insight that a grammar serves a dual role; namely, it should be able to parse inputs \textit{and also produce inputs a system accepts}.
In our work, we treat violations along either of these axes as grammar faults, and propose a two-phase repair technique which loosens the grammar to improve parsing, and tightens the grammar to restrict producing.
We take inspiration from spectrum-based fault localization techniques to rank suspicious rules and nonterminals in the grammars.
\replaced{On the real-world faults, repair closes 73\% of the F1 gap to the developers' fixed grammars. Used for grammar-based fuzzing under a fixed time budget that includes the repair, the repaired grammars move input acceptance and coverage toward those of the fixed grammars.}{
We demonstrate our technique on a wide variety of targets, spanning network protocols, APIs, and database query languages, newly mined from software repositories as well as collected from grammar mining and inference literature.}
\end{abstract}


\section{Introduction}

\replaced{Grammar-based testing generates inputs from a grammar that describes a system's input format, so that inputs are structurally valid and reach code beyond the parser~\cite{godefroid2008grammar,hodovan2018grammarinator,eberlein2020evolutionary}.
Grammar-based fuzzers such as Nautilus~\cite{aschermann2019nautilus} and LangFuzz~\cite{holler2012fuzzing} have found many bugs this way, and language-based testing tools such as Fandango~\cite{zamudio2025fandango} and ISLa~\cite{steinhofel2022input} build on grammars to produce diverse, syntactically valid inputs.
All of these depend on the grammar: an input the grammar cannot produce is never tested, and an input it wrongly produces is rejected before it reaches the code under test.}{
Fuzzing is a well established software testing technique to automatically generate a huge amount of inputs to test a software system. 
However, while simple lexical fuzzers have been shown to be effective in a wide variety of domains, they struggle to test complex systems. 
Such systems are better tested with \textit{grammar-based} fuzzers~\cite{godefroid2008grammar,hodovan2018grammarinator,eberlein2020evolutionary}, which generate structurally-valid inputs based on a grammar. 
This allowed fuzzers like Nautilus~\cite{aschermann2019nautilus} or LangFuzz~\cite{holler2012fuzzing} to discover a large number of bugs. 
Grammars are also the basis of the emerging language-based testing (LBT). Language-based fuzzers like Fandango~\cite{zamudio2025fandango} and ISLa~\cite{steinhofel2022input} leverage formal input specifications (grammars) to produce a large amount of diverse syntactically correct inputs, given a grammar. 
}

Manually writing grammars useful to produce syntactically correct and diverse inputs while capturing all of the features of the format is a challenging and time consuming task, especially for complex software systems. 
Further, once a grammar was written to test a system, if a systems evolves, the grammar should \textit{also} evolve. 
However, correcting the grammar to match the new behavior of the system under test (SUT) is far from trivial, and must be done manually. 
Thus, being able to \textit{automatically repair grammars} given novel inputs would significantly simplify grammar-based testing.

There are separate lines of work concerned with generating grammars with machines.
White-box techniques infer grammars directly from source code~\cite{bettscheider2025inferring}, which tend to err on the side of being overly permissive, i.e., overapproximating the input language.
Black-box techniques infer grammars from examples~\cite{kulkarni2021learning,arefin2024fast}, which tend to err on the side of underapproximating and/or overfitting if not enough samples are provided.
Another source of machine-generated grammars are those generated from natural language specifications, e.g., recent work infers protocol specifications \removed{(in grammar form)} directly from an RFC specification~\cite{liu2025synthesizing}, but these grammars can \textit{also} be incomplete due to myriad factors (hallucinations, limited understanding ability of LLMs, etc.); the approach in that paper has an in-built LLM-aided repair phase \added{to improve the generated grammars. However, the resulting grammars often remain incorrect, and the repair is only a built-in feedback prompt loop, not a dedicated repair tool.} 
Regardless of their source, be it from humans or machines, grammars that are just right (neither over- nor under-approximate) are hard to come by.
Surprisingly, the literature on how to \textit{detect}~\cite{raselimo2024spectrum} or \textit{repair} faults \added{in} grammars is thin and domain-limited, e.g., Raselimo et al.~\cite{raselimo2021automatic} investigated the feasibility of repairing Pascal grammars written by students.

In this work, we propose GrammarTailor, an \emph{automated grammar repair} \added{(AGR)} tool for real-world faulty grammars.  
Given a grammar and a set of inputs that either (1) \textit{don't parse and should}, or that (2) \textit{parse and shouldn't}, our approach applies a set of mutations to the grammar that either make the grammar more or less permissive, taking inspiration from the field of \textit{automated program repair} (APR).
Further, we take advantage of the dual nature of grammars: they can be used as \removed{both} \textit{parsers and} \removed{as} {producers}, which allow us to \replaced{ensure}{make sure} that candidate grammar\replaced{s}{mutations} are not too permissive given a system that should accept inputs according \replaced{to its syntax}{to the syntax it specifies}.
Specifically, we generate inputs from candidate repairs and pass them to a SUT, and leverage the feedback we receive to further refine the grammar.
Throughout, we apply an extended version of spectrum-based fault localization (SBFL) for accurate grammar repair.

\added{GrammarTailor targets grammar-based testing workflows that rely on an explicit, possibly imperfect grammar, where the grammar must keep up with the SUT. GrammarTailor repairs such grammars, either human written, produced by inference tools or LLMs.
It only needs a grammar, a set of example inputs, and a SUT that accepts or rejects inputs.}
As a primary evaluation of GrammarTailor, we curated a\removed{n evaluation} benchmark of 14 real-world grammar faults mined from GitHub and \replaced{assess whether the repairs produced by our approach match human made repairs}{investigated whether our approach could produce the same repairs that were made by humans}, finding that \replaced{most}{the vast majority of} inputs that were ``failing'' w.r.t. the faulty grammar could be made to pass in our repaired grammar, with high precision and recall. \replaced{To show that it extends to machine-generated grammars, we also applied GrammarTailor to three grammars inferred with white-box techniques, two inferred with black-box techniques, and many protocol grammars inferred by an LLM-based technique, and used the repaired grammars for grammar-based fuzzing.}{
To show generality, we selected three grammars created with white-box, two from black-box, and two from LLM-based inference, and showed that GrammarTailor can effectively be applied to them, showing that our repair techique can repair not only human-generated faulty grammars.}

Our main contributions are:
\begin{itemize}
    \item \replaced{a novel technique to localize and repair faults in grammars, and validate candidate repairs against the SUT}{a novel technique to localize faults in grammars, repair them, and validate candidate grammars for various software systems};
    \item an implementation of this in a tool called GrammarTailor, targeting the Fandango grammar format;
    \item an evaluation of GrammarTailor on a new benchmark of real-world and inferred grammar faults, \added{including how the repaired grammars change grammar-based fuzzing.}
\end{itemize}

The remainder of the paper is structured as follows:
Section~\ref{sec:bg} sketches background on grammars for unfamiliar readers;
Section~\ref{sec:approach} presents our approach in detail;
Section~\ref{sec:evaluation} presents our benchmark and evaluation;
Section~\ref{sec:limitationsandthreats} discusses limitations and threats to validity;
Section~\ref{sec:related} discusses related literature; and finally, 
Section~\ref{sec:conclusion} concludes.

\section{Background}
\label{sec:bg}

As we are concerned with repairing grammars, we include a short primer on grammars here for reference.
A context-free grammar (CFG) is defined as a 4-tuple $G = (V, \Sigma, R, S)$: $V$ is a finite set of \textit{nonterminal} symbols, essentially variables in the grammar;
$\Sigma$ is a finite set of \textit{terminal} characters, where $V \cap\Sigma=\emptyset$;
$R$ is a finite relation $V \times(V \cup\Sigma)^*$ specifying the \textit{productions} or \textit{re-write rules} in the grammar, describing how nonterminals can be \textit{expanded};
$S$ is the start symbol, i.e., where the grammar begins.
An example of a grammar, written in the Fandango~\cite{zamudio2025fandango} format, is included below:

{\footnotesize
\begin{verbatim}
<start> ::= <age> ", " <name> ", " <job>
<age>   ::= <nonzero_digit><digit>*
<name>  ::= <char>+ ' ' <char>+
<job>   ::= `author' | `reviewer'
\end{verbatim}
}

In the above grammar, \texttt{<start>} is the start symbol, each line represents a production rule, the two possible expansions of \texttt{<job>} on the fourth line are alternatives, all symbols between brackets are nonterminals, and quoted symbols are terminals.
In the case of \texttt{<age>}, valid ages are a non-zero digit followed by arbitrarily many further digits (a concatenation, and a Kleene star repetition).
We will apply mutations to grammars in this format, adding/removing alternatives, repetitions, etc., to loosen and tighten the grammars.

\section{Approach}
\label{sec:approach}

We present our novel automated grammar repair approach \added{(Figure~\ref{fig:approach})} that can be used to localize the faulty nonterminals in the grammar, apply fix templates to generate patches, and automatically validates them against a SUT. 
\removed{Figure~\ref{fig:approach} shows the overview of the GrammarTailor repair pipeline.} 
Our pipeline is divided into three main parts.

\paragraph*{Grammar \& Test Inputs} 
We start with a faulty Fandango specification (though one can adapt grammars into Fandango, and then use our approach). 
We begin the pipeline by collecting a set of test inputs that should be accepted by the SUT. 
For each input, we assess if the faulty grammar can successfully parse them or not. 
This process gives us two sets of inputs, set (I) \emph{inputs that parse and should parse}, and set (II) \emph{inputs that don't parse but should parse}.

\paragraph*{Loosening Phase} During the \emph{Loosening} phase, we focus on localizing and repairing parse errors. 
We first apply a derived form of \emph{Spectrum-based Fault Localization (FL, or SBFL)} to rank the nonterminals of the grammars according to their suspiciousness score. 
To compute the Ochiai metric used for the ranking score, the FL assesses how often a nonterminal was used for successfully parsed inputs and how often for inputs where the parsing failed. 
The system further analyzes the parsing behavior to classify each nonterminal into one of the following categories: Finished, Partially Parsed, or Not Parsed.
Next, to \emph{Automatically Repair the grammar} \removed{(AGR)}, a range of fix patterns (mutation operators) are applied to the most suspicious nonterminals. 
The goal of this step is to loosen the grammar, meaning that the grammar becomes less restricted to be able to parse all the inputs that should be parsed. 
This loosening phase continues to mutate the grammar until all the inputs can be parsed or a specific budget is consumed. 
At the end, a ranked list of potentially patched grammars is available.

\paragraph*{Tightening Phase} 
Grammars that pass the loosening phase are scored based on how many failing inputs they now handle, and equivalent grammars are ranked by fuzzing from them and passing inputs to the SUT.
If it only generates inputs that are accepted, a valid fixed grammar is already found. 
Otherwise, the sets of accepted and rejected inputs can again be leveraged to perform FL to detect which nonterminal rules are now \textit{too permissive} and need to be restricted. 
Once those locations are identified, a set of mutation operators is applied to the most suspicious locations. 
This tightening phase is repeated until a patched grammar can successfully parse all the inputs that should be parsed and only generates inputs that are accepted by the SUT, then we have a \emph{valid} patch candidate. 
A further validation step can be conducted on test inputs that should not be accepted by the SUT and should also not be parsed by the grammar. 
Finally, the \emph{correctness} of the patch can be manually confirmed.

\paragraph*{Skip to Tightening}
\replaced{For}{Do note that} faults that are purely handled by tightening (e.g., if no ``not parsing and should'' inputs are provided), our approach \replaced{starts}{can start} from the tightening phase using the ``parsing and shouldn't'' together with the SUT. \removed{to tighten the grammar directly}

\newcommand{\cmark}{\textcolor{green!50!black}{\checkmark}}
\newcommand{\xmark}{\textcolor{red!70!black}{\ding{55}}}
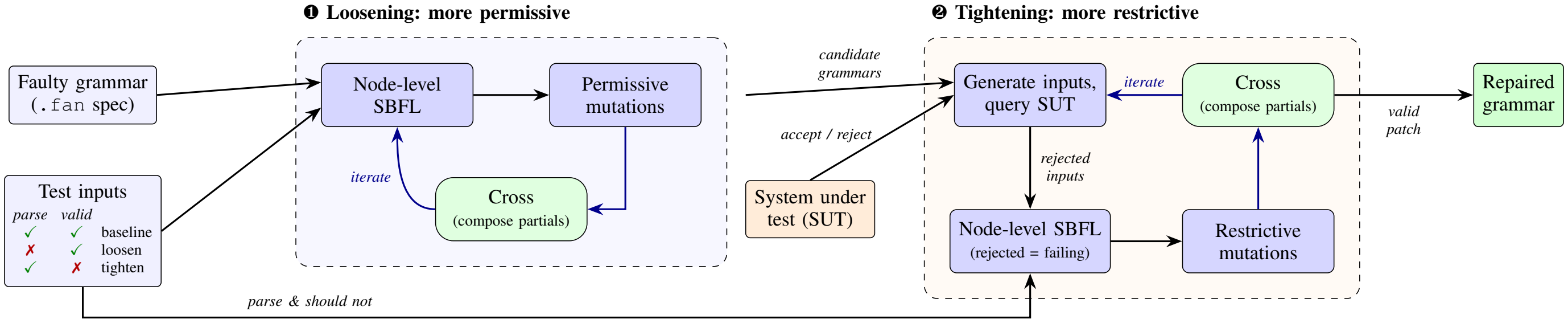
\begin{figure*}[t]
    \centering
    \resizebox{\textwidth}{!}{%
    \begin{tikzpicture}[
        font=\small,
        node distance=6mm,
        io/.style={draw, rounded corners=2pt, fill=blue!6, align=center,
                   minimum height=8mm, inner sep=4pt},
        sut/.style={draw, rounded corners=2pt, fill=orange!15, align=center,
                    minimum height=8mm, inner sep=4pt},
        proc/.style={draw, rounded corners=3pt, fill=blue!16, align=center,
                     minimum height=10mm, minimum width=24mm, inner sep=4pt},
        cross/.style={draw, rounded corners=8pt, fill=green!12, align=center,
                      minimum height=10mm, minimum width=24mm, inner sep=3pt},
        result/.style={draw, rounded corners=2pt, fill=green!18, align=center,
                    minimum height=10mm, inner sep=4pt},
        phase/.style={draw, dashed, rounded corners=6pt, inner sep=4mm},
        flow/.style={-{Stealth[length=2.5mm]}, thick},
        loop/.style={-{Stealth[length=2.5mm]}, thick, blue!55!black},
        lbl/.style={font=\scriptsize\itshape, align=center},
        ttl/.style={font=\bfseries\small, anchor=south west},
    ]

    \node[io] (gram) {Faulty grammar\\(\texttt{.fan} spec)};
    \node[io, below=8mm of gram] (tests)
        {Test inputs\\[2pt]
         \scriptsize\setlength{\tabcolsep}{3pt}%
         \begin{tabular}{@{}cc@{\hskip 4pt}l@{}}
            \textit{parse} & \textit{valid} & \\
            \cmark & \cmark & \scriptsize baseline\\
            \xmark & \cmark & \scriptsize loosen\\
            \cmark & \xmark & \scriptsize tighten\\
         \end{tabular}};

    \node[proc, right=26mm of gram] (flL) {Node-level\\SBFL};
    \node[proc, right=12mm of flL] (mutL) {Permissive\\mutations};
    \node[cross, below=13mm of $(flL)!0.5!(mutL)$] (crossL) {Cross\\\scriptsize(compose partials)};

    \node[sut, right=25mm of crossL] (sut) {System under\\test (SUT)};

    \draw[flow] (flL) -- (mutL);
    \draw[loop] (mutL.south) |- (crossL.east);
    \draw[loop] (crossL.west) to[out=180,in=270]
        node[lbl, blue!55!black, pos=0.55, left=1pt] {iterate} (flL.south);

    \node[proc, right=40mm of mutL] (fuzz) {Generate inputs,\\query SUT};
    \node[cross, right=12mm of fuzz] (crossT) {Cross\\\scriptsize(compose partials)};
    \node[proc, below=13mm of fuzz] (flT) {Node-level SBFL\\\scriptsize(rejected = failing)};
    \node[proc, below=13mm of crossT] (mutT) {Restrictive\\mutations};

    \draw[flow] (fuzz.south) -- (flT.north)
        node[lbl, midway, right=1pt] {rejected\\inputs};
    \draw[flow] (flT) -- (mutT);
    \draw[loop] (mutT.north) -- (crossT.south);
    \draw[loop] (crossT.west) --
        node[lbl, blue!55!black, midway, above] {iterate} (fuzz.east);

    \node[result, right=22mm of crossT] (repaired) {Repaired\\grammar};

    \draw[flow] (gram.east) -- ([yshift=2mm]flL.west);
    \draw[flow] (tests.east) -- ([yshift=-2mm]flL.west);
    \draw[flow] ($(mutL.east)+(7mm,0)$) -- node[lbl, midway, above] {candidate\\grammars}
        ([yshift=2mm]fuzz.west);
    \draw[flow] (tests.south) |- ($(flT.south)+(0,-7mm)$)
        node[lbl, pos=0.62, above] {parse \& should not} -- (flT.south);
    \draw[flow] (sut.north) -- (fuzz.west)
        node[lbl, pos=0.2, above=2mm, xshift=-2mm] {accept / reject};
    \draw[flow] (crossT.east) -- node[lbl, midway, below=1pt] {valid\\patch} (repaired.west);

    \begin{scope}[on background layer]
        \node[phase, fill=blue!3, fit=(flL)(mutL)(crossL)] (boxL) {};
        \node[phase, fill=orange!4, fit=(fuzz)(crossT)(flT)(mutT)] (boxT) {};
    \end{scope}
    \node[ttl] at ([yshift=1mm]boxL.north west)
        {\ding{182} Loosening: more permissive};
    \node[ttl] at ([yshift=1mm]boxT.north west)
        {\ding{183} Tightening: more restrictive};

    \end{tikzpicture}}
    \caption{Overview of the \textsc{GrammarTailor} repair pipeline. A faulty grammar, test-input sets, and SUT enter on the left. Each test input is characterized by whether the grammar \emph{parses} it and
    whether it is \emph{valid} (should parse / be accepted): inputs that parse and should are the baseline, inputs
    that fail to parse but should drive \textbf{loosening}, and inputs that parse but should not drive
    \textbf{tightening}. \emph{Node-level} fault localization ranks suspicious non-terminals in both phases.
    The loosening phase applies permissiveness-increasing mutations and iterates until every input that should parse
    does, composing complementary partial patches in a \emph{Cross} step between iterations. Surviving candidate
    grammars are then used \emph{as producers} in the tightening phase: generated inputs are checked against the SUT,
    and inputs the SUT \emph{rejects} become the failing signal for a new round of node-level localization and
    restrictiveness-increasing mutations (again with a \emph{Cross} step). The result is a \emph{valid} patch that
    parses all should-parse inputs and produces only SUT-accepted inputs.}
    \label{fig:approach}
\end{figure*}

\subsection{Grammar, Test Inputs, and System Under Test}
The pipeline starts with a faulty \emph{grammar} written as Fandango specification. 
For example, consider the real world faulty grammar for \texttt{acl2\_float}\footnote{
Fixed grammar here: \url{https://github.com/acl2/acl2/commit/5dc5b0}. See parent commit for broken grammar.} 
in Figure~\ref{fig:grammaracl2}, which we will use to illustrate the loosen phase.
The issue here is that the suffix should be optional, not mandatory.

\begin{figure}
    \centering
    \lstset{style=grammar}
    \begin{lstlisting}
<start> ::= <floating_constant>
<floating_constant> ::= 
  <significand> <f_suffix>? | 
  <significand> <exponent> <f_suffix>?

<significand> ::= 
    <digits> '.' <digits> | 
    <digits> '.' | 
    '.' <digits>
<exponent> ::= <e> <sign>? <digits>
<e> ::= 'e' | 'E'
<sign> ::= '+' | '-'

# trailing <fx> should be optional
<f_suffix> ::= <f> | <l> | <f> <fsize> <fx>
<f> ::= 'f' | 'F'
<l> ::= 'l' | 'L'
<fsize> ::= '16' | '32' | '64' | '128'
<fx> ::= 'x'  
    \end{lstlisting}
    \caption{\replaced{Faulty real world}{Example real world faulty} \texttt{acl2} grammar, some nonterminals \replaced{omitted}{elided for brevity}.}
    \label{fig:grammaracl2}
\end{figure}

We are concerned with semantic grammar errors, not syntactic, and we localize the faulty rule in the grammar with a set of given passing and failing inputs:
\begin{enumerate}
    \item inputs that parse and should parse (always required);
    \item inputs that do not parse and should parse (for loosening);
    \item inputs that parse and should \textit{not} parse (for tightening);
    \item optionally, inputs that do not parse and should not parse.
\end{enumerate}

Finally, if the user supplies a \textit{system under test} \replaced{,which}{ SUT (e.g., a system that} accepts inputs with structure described by the grammar being repaired\removed{)}, that SUT is used during the \textit{tightening} phase.

\subsection{Loosening Phase}

The loosening phase focuses on localizing and fixing parse errors; first, rules are ranked by fault localization, then grammar mutations which expand or shift the accepted language are applied.
We discuss fault localization first.

\subsubsection{Fault Localization}

Given a faulty grammar and the two sets of test inputs, the pipeline starts by attempting to parse all the test inputs\removed {using the parser}. 
If the grammar is correct, all valid inputs will be parsed successfully and no repair is needed. 
If the grammar is faulty, it will fail to parse at least one input. 
For inputs that fail to parse (but should after this phase), we collect \textit{parse progress} from the parser.
Thus, each nonterminal can be classified into one of the three categories:

\begin{itemize}
    \item \textbf{Finished:} The nonterminal was entered during parsing and its entire production was successfully matched. All symbols in its expansion were parsed without error. These rules likely contain no faults. 
    \item \textbf{Partial:} The nonterminal was entered and parsing progressed through part of its production, but failed before completion. 
    This is strong evidence that the rule is linked to the fault. 
    Partial parsing often indicates that the structure of the rule does not match the expected input, e.g., due to missing symbols, or missing repetitions.
    \item \textbf{Not Parsed:} The nonterminal was detected from the input but was never actually entered. 
    \replaced{While this provides some evidence for the fault, this information alone is not sufficient to detect if the parsing fails before reaching the point where the nonterminal would be expanded, or when the first token of the rule does not match the input.}
    {This can occur when parsing fails before reaching the point where the nonterminal would be expanded, or when the first token of the rule does not match the input. 
    This does provide some evidence for the fault, but this information alone is not sufficient to detect if the rule is incompatible with its context (i.e., where it appears in other productions), or if the first symbol of the rule is faulty.}
\end{itemize}

We \replaced{localize}{localise} the faulty production with a spectrum-based, \emph{\replaced{normalized}{normalised} Ochiai} suspiciousness score computed from parser coverage. 
\replaced{We}{Rather than scoring each nonterminal as a single unit, we} score each occurrence of a symbol on the right-hand side of a production separately, then attribute the result back to the owning rule.

\paragraph{Coverage}
Let $E$ be the set of right hand side (RHS) positions across all productions: each symbol
occurrence, and each grouping (alternation, repetition, optionality), on a RHS.
For each test input $i$, the parser classifies every $e \in E$ as
\emph{finished} (fully matched), \emph{partial} (entered but not completed), or \emph{not parsed} (predicted only), as described above. 

Consider the \texttt{<f\_suffix> ::= ...} production in Figure~\ref{fig:grammaracl2}, whose floating-point suffix is
on a rejected input such as \texttt{1.5f32}. The significand \texttt{1.5} and
the symbols \texttt{<f>} and \texttt{<fsize>} all match, so their positions are
\emph{finished}; the third alternative's concatenation is entered but stalls at
its \texttt{<fx>} position---the grammar demands a trailing \texttt{x} the input
lacks---making that position \emph{partial}; and positions never reached on this
input, such as those of \texttt{<exponent>}, are \emph{not parsed}. We weight
the stall signal highest:
\begin{equation}
  w(e, i) \;=\; 1\cdot\mathrm{fin}(e,i) \;+\; 3\cdot\mathrm{part}(e,i)
            \;+\; 2\cdot\mathrm{ns}(e,i),
\end{equation}
then $L_1$-normali\replaced{z}{s}e each input so inputs contribute equally:
\begin{equation}
    w'(e,i) = w(e,i) / \sum_{e'} w(e',i)
\end{equation}

\paragraph{Suspiciousness.}
With $F$ the number of failing (rejected) inputs, aggregate over passing and
failing inputs,
\begin{equation}
  p(e) = \!\!\sum_{i \in \text{pass}}\!\! w'(e,i), \qquad
  f(e) = \!\!\sum_{i \in \text{fail}}\!\! w'(e,i),
\end{equation}
and score each element by Ochiai (taken as $0$ when the denominator vanishes):
\begin{equation}
  \mathrm{susp}(e) \;=\;
    \frac{f(e)}{\sqrt{\bigl(f(e) + p(e)\bigr)\cdot F}}.
  \label{eq:ochiai}
\end{equation}

\paragraph{Attribution.}
Every RHS position belongs to exactly one production, so each score is
attributed to the rule on whose right-hand side it appears. A rule's
suspiciousness is that of its most-suspicious position,
\begin{equation}
  \mathrm{susp}(N) \;=\;
    \max_{\,e \,\in\, \mathrm{rhs}(N)} \mathrm{susp}(e).
\end{equation}
\replaced{A parse stall attaches to a single RHS position, so scoring positions individually keeps a signal that whole-rule scoring dilutes across the rule's coverage. In \texttt{acl2\_float} (Table~\ref{tab:scores-acl2-float}) this lifts the true fault \texttt{<f\_suffix>} from rank 10 to rank 2.}{
Scoring at the level of individual positions recovers signal that whole-rule scoring averages away: a parse stall attaches to a single RHS position, but pooling a rule's entire coverage dilutes it. In \texttt{acl2\_float} (Table~\ref{tab:scores-acl2-float}) this lifts the true fault \texttt{<fl\_suffix>} from rank 10 (under  whole-rule scoring) to rank 2.}

\begin{table}[t]
  \centering
  \footnotesize
  \caption{SBFL suspiciousness for \texttt{acl2\_float}. Ochiai score, node-level (per-use-site, collapsed to owning rule) vs.\ rule-level, sorted by node-level. Labelled fault rule marked $\star$.}
  \label{tab:scores-acl2-float}
  \begin{tabular}{lrr}
    \toprule
    Rule & Node-level & Rule-level \\
    \midrule
    \texttt{\textless fx\textgreater}                & 0.234 & 0.366 \\
    \texttt{\textless f\_suffix\textgreater}$\star$ & 0.156 & 0.100 \\
    \texttt{\textless l\textgreater}                 & 0.150 & 0.230 \\
    \texttt{\textless e\textgreater}                 & 0.146 & 0.224 \\
    \texttt{\textless exponent\textgreater}          & 0.146 & 0.224 \\
    \texttt{\textless floating\_constant\textgreater} & 0.146 & 0.129 \\
    \texttt{\textless significand\textgreater}       & 0.141 & 0.129 \\
    \texttt{\textless fsize\textgreater}             & 0.095 & 0.145 \\
    \texttt{\textless digits\textgreater}            & 0.084 & 0.129 \\
    \texttt{\textless start\textgreater}             & 0.084 & 0.129 \\
    \texttt{\textless f\textgreater}                 & 0.063 & 0.096 \\
    \texttt{\textless sign\textgreater}              & 0.039 & 0.059 \\
    \bottomrule
  \end{tabular}
\end{table}

\subsubsection{Automated Repair}

The objective of the repair is to automatically apply small modifications, \emph{mutations}, to the faulty grammar to transform it into a correct grammar. 
Mutations could be applied to any rule, but we leverage the previously most likely fault locations to apply targeted mutations to those nonterminal rules. 

\paragraph{Fix Patterns \& Mutation Operators}

During the \emph{loosening} phase, the goal is to fix all the parse errors, thus we apply a set of mutation operators enumerated in Table~\ref{tab:fix_patterns_loosening} \removed{that allow} to make the grammar more permissive. \removed{and diverse.}
We also allow for mutations that \textit{shift} the accepted language (e.g., adding symbols within concatenations), like \texttt{LitInsertion} in the table.

\begin{table}[h]
    \centering
    \footnotesize
    \caption{Fix patterns applied during the loosening phase}
    \begin{tabular}{lr}
    \toprule
        Operator & Description \\
        \midrule
        \texttt{AltInsertion}    & Add an alternative to a rule \\
        \texttt{Insertion}       & Insert terminal or nonterminal \\
        \texttt{LitInsertion}    & Insert mined terminal from parse stall \\
        \texttt{DupRemove}      & Add a shortened copy of a \\
        & concatenation as a new alternative \\
        \texttt{RepBoundsLoosen} & Widen a \{n,m\} repetition range \\
        \texttt{RepIntroduction} & Wrap a symbol in \texttt{*}, \texttt{+}, or \texttt{?} \\
        \bottomrule
    \end{tabular}
    \label{tab:fix_patterns_loosening}
\end{table}

In Figure~\ref{fig:grammaracl2}, \removed{we introduced} a faulty real world grammar \removed{that} contains the rule:

{\footnotesize
\begin{verbatim}
<f_suffix> := <f> | <l> | <f> <fsize> <fx>
\end{verbatim}
}

This rule is not able to parse a float size without a suffix, which is actually required by the developers. 
\removed{So,} To loosen the grammar, we can apply the \texttt{DupRemove} rule to add \texttt{<f> <fsize>} as an alternative to \texttt{<f\_suffix>}; this would achieve exactly the fix made in the commit.
However, there is another rule that can fix the grammar: applying \texttt{RepIntroduction} to the \texttt{`x'} symbol in \texttt{<fx>} directly.

\paragraph{Fix strategy}
In the guided repair phase, all the fix patterns are applied to all the most suspicious nonterminal rules to explore all the potential changes that could make the most likely nonterminals parse all the valid inputs that were previously not parsed.
We apply relatively cheaper mutations (like \texttt{DupRemove}, \texttt{RepIntroduction}) first to \textit{all} of the most suspicious rules before trying more expensive mutations.
Mutations such as \texttt{Insertion} and \texttt{AltInsertion} are comparatively more expensive as there are many literals and nonterminals to try; we try to insert existing nonterminal and terminal symbols, as well as terminals mined from stalled parses through \texttt{LitInsertion}.

After each round of mutations, the patch candidates are evaluated based on the amount of valid samples that they can parse. If a perfect candidate is found that can parse all the inputs, we move on to the \emph{tightening} phase. If no perfect candidate is found, all patch candidates are passed along, sorted by how well they scored on the current set of inputs, and the \emph{loosening} phase repeats, starting again with the FL.

Since grammars might contain several faults requiring a sequence of fixes in the same or different locations, the individual faults might already be fixed by patch candidates after the first iteration of the \emph{loosening} phase. 
Thus, \emph{merging patch candidates} will be performed after each mutation round.

\subsubsection{Merging Patch Candidates}

To address multiple faults in grammars, we include a step that merges the best candidate grammars if no perfect candidate is found. 
To illustrate, assume an set of inputs $I = i_0, i_1, ...$ that should be parsed but aren't, and let $g_0, g_1$ be candidate repaired grammars such that $g_0$ parses $i_0$ and not $i_1$, and vice-versa for $g_1$. 
Here, there is no perfect match, but both partial matches \textit{compose} cleanly.
To see if $g_0$ and $g_1$ can be combined, we assess which nonterminal rules differ between the two grammars. 
If both changes are in distinct locations, we simply merge the grammar by taking the nonterminal rule from each partial patch. 
If both changes occur in the same nonterminal rule, both rules are kept as two alternatives for the given nonterminal. 
Perfect candidates found this way are passed to the \emph{tightening} phase.
If no perfect patch is found, all are passed to \emph{tightening}, ranked by the amount of valid test inputs that they can successfully parse.

\subsection{Tightening Phase}

Each candidate grammar from the loosening phase will be used \textit{as a producer} to generate inputs. 
For each input, we check if the SUT accepts \replaced{it}{the generated input}. 
If the candidate grammar only produces inputs that are accepted, a valid fixed grammar is already found. 
Otherwise, the sets of accepted and rejected inputs \replaced{are}{can be} leveraged to perform FL to detect which nonterminal rules are now to\added{o} permissive and need to be restricted. 

\subsubsection{Fault Localization}

Similarly to the \emph{loosening} phase we use a form of SBFL to identify the most likely faulty nonterminals. 
However, this time we don't assess the suspiciousness based purely on the parsing capabilities of the grammar but mostly by identifying differences in the nonterminals involved during the production of inputs that were accepted versus rejected by the SUT. 
\replaced{Inputs that are generated but do not pass the SUT are considered ``failing'' for SBFL purposes.}
{Specifically, inputs that are generated but do not pass the SUT are the ``failing'' inputs for SBFL purposes.}

\subsubsection{Automated Repair}

\replaced{R}{Automatically r}epairing too\added{-}permissive grammars requires \removed{completely} different fix patterns that make the grammar more restrictive, hence \removed{the} \textit{tightening};
\replaced{these are enumerated in Table~\ref{tab:fix_patterns_tightening}.}
{The mutation operators enumerated in Table~\ref{tab:fix_patterns_tightening} were implemented for this phase.} 

\begin{table}[h]
    \centering
    \footnotesize
    \caption{Fix patterns applied during the tightening phase}
    \begin{tabular}{lr}
    \toprule
        Operator & Description \\
        \midrule
        \texttt{AltRemoval}       & Remove an over-permissive alternative \\
        \texttt{RuleSplit}        & Duplicate a rule shared by $\geq$2 sites, \\ 
        & then restrict the copy for one use-site  \\
        \texttt{Removal}          & Remove symbol(s) from a concatenation \\
        \texttt{RepBoundsTighten} & Narrow a \{n,m\} repetition range \\ 
        \texttt{RepRemove} & Remove a *, +, ? \\
        \bottomrule
    \end{tabular}
    \label{tab:fix_patterns_tightening}
\end{table}

\removed{During the loosening phase, several insertions might be performed, those can be alternatives to an existing rule or whole new nonterminals, or simply terminals.}
By adding many alternatives \added{in the loosening phase}, the grammar \replaced{may contain}{most probably now contains} some alternatives or concatenations that are not required for parsing and \removed{even} lead to the production of invalid inputs. 
\replaced{Rules like \texttt{AltRemoval} and \texttt{Removal} are designed to remove such spurious cases, and rules like \texttt{RepBoundsTighten} and \texttt{RepRemove} tighten repetitions.}
{Thus, \texttt{AltRemoval} will iterate over the alternatives of the suspicious rules identified from the samples rejected by the SUT. 
Similarly, \texttt{Removal} removes symbols from a concatenation. 
Also, \texttt{RepBoundsTighten} simply reduces the repetition range until all the produced inputs are accepted by the SUT.}

For more complex faults, \replaced{the \texttt{RuleSplit} operator can}{it can be essential to} duplicate and reduce some rules. 
\removed{This is done by the \texttt{RuleSplit} operator.} 
Assume, e.g., that a grammar is using the \texttt{<number>} nonterminal at several places. 
However, in one occurrence, only positive numbers are accepted; then \texttt{<number>} can be split, e.g., into \texttt{<number\_0>} and \texttt{<number\_1>}, and one of the two alternatives can be further restricted.
In general, during the guided repair phase, the fix patterns are applied to the most suspicious nonterminal rule.

In the ongoing \texttt{acl2} example, as we saw earlier, there are actually a few different ways that the grammar can be fixed, but also, there are some \textit{overly general} mutations that can be applied that look plausible given the provided input set.
To illustrate, consider the \texttt{<fx> ::= `x'?} mutation discussed previously.
Another valid mutation is \texttt{<fx> ::= `x'*}, as the \texttt{`x'} is still optional.
This is precisely the kind of overgeneralization that SUT testing catches, as inputs generated in the lat\added{t}er case will routinely fail to be accepted by the SUT.
Thus, that candidate repair is buried.

\removed{At the end of repair, the best candidates are reported: those that (a) accept all inputs that should parse and (b) reject all inputs that should not parse.} 

\replaced{As in loosening, candidates are ranked after each round, the main difference in the tightening phase is that they are ranked based on how many SUT-rejected inputs they exclude.
If a candidate correctly excludes all SUT-rejected inputs, we have a plausible patch, and partial patches that exclude disjoint sets of different inputs are merged.}
{Since grammars might contain several faults requiring a sequence of fixes, or fixes need to stack up before reaching a perfect patch, patch candidates are evaluated after each round of mutations on the amount of valid samples that it can parse. 
If a candidate can parse all the samples correctly, we have a perfect patch; otherwise, the candidates will be ranked by the score on the current set of inputs. 
They are essentially ranked based on the progress they make towards rejecting inputs they should reject, analogous to the ranking in the loosen phase.
Finally, as was the case in loosening, we merge partial patches as long as they successfully reject \textit{different} inputs.}

\begin{algorithm}
    \small
    \caption{Repair Pipeline Algorithm}
    \begin{algorithmic}
        \Require Grammar $G$
        \Require Test inputs $T = T\_parsing \cup T\_should$
        \Require Repair budget $B$
        
        \State $T\_parsing$: inputs that parse and should parse 
        \State $T\_should$: inputs that do not parse but should parse

        \State Candidate Grammars $\mathcal{G} = \emptyset$
        
        \Comment{Phase 1: Loosening Grammar}
        \While{$T\_should \neq \emptyset$ and budget $b < B$} 
            \State LocalizeFault() 
            \State $\mathcal{G} = \{G_1,\ldots,G_n\} \gets \Call{Repair}{}$
        \EndWhile
        
        \For{$G \in \mathcal{G}$}
            \If{$G$ parses all inputs in $T$}
                \State $G^* \gets G$ \Comment{Perfect candidate}
                \State \replaced{\textbf{break}}{\Return $G^*$}
            \EndIf
        \EndFor
        \If{\replaced{no $G^*$ found}{else}}
            \State $\mathcal{G} \gets$ MergePatchCandidates()
            \Statex \removed{\Return $\mathcal{G}$}
        \EndIf
        
        \Comment{Phase 2: Tightening Grammar}
        
        \Statex Produced Inputs = $\mathcal{I} = \{I_1,\ldots,I_m\}$
        
        \Statex Valid Inputs $\mathcal{V} = \emptyset$
        
        \Statex Rejected Inputs $\mathcal{R} = \emptyset$
        
        \For{$I \in \mathcal{I}$}
            \If{SUT accepts $I$}
                \State $\mathcal{V} \gets \mathcal{V} \cup \{I\}$
            \Else
                \State $\mathcal{R} \gets \mathcal{R} \cup \{I\}$
            \EndIf
        \EndFor
        
        \While{$\mathcal{R} \neq \emptyset$ and budget $b < B$}
            \State LocalizeFault() 
            \State $\mathcal{G} \gets \Call{Repair}{}$
        \EndWhile

        \Comment{Patch Validation}
        
        \For{$G \in \mathcal{G}$}
            \If{$G$ parses all inputs in $T$ \replaced{and}{$\land$} $G$ produces only valid inputs}
                \State $G^* \gets G$ \Comment{Perfect patch found}
                \State \Return $G^*$
            \EndIf
        \EndFor
        \If{\replaced{no $G^*$ found}{else}}
            \State $\mathcal{G} \gets$ MergePatchCandidates()
            \State \Return $\mathcal{G}$
        \EndIf
    \end{algorithmic}
    \label{algorithm}
\end{algorithm}

\subsection{Patch Validation}

\added{The final candidates are the result of a sequence of loosening and tightening mutations illustrated in Algorithm~\ref{algorithm}. Every rule is built from terminals, nonterminals and alternatives, and the mutations add, modify, and remove each of these as well as repetitions, so a complex fix can be assembled from smaller changes.} \replaced{To validate those patches}{ For patch validation}, we follow the same approach as in automated program repair: a patch is considered valid if \replaced{all the tests pass.}{if it passes all the tests.}
For grammar repair, a valid patch must 1) be able to parse all the valid test inputs, and 2) only produce inputs that the SUT can handle. 
\added{Two grammars can describe the same language differently, so we supplemented this with two experiments: we generate 1,000 inputs from the golden grammar and try to parse them with the patch candidate (held-out recall), and we generate 1,000 inputs from the patch candidate and try to parse them with the golden grammar (precision).}
A patch is considered correct after a manual verification of the generated valid patch grammar.

\section{Evaluation}
\label{sec:evaluation}

In this section, we introduce our curated evaluation benchmark, introduce the research questions and present the results.

\subsection{Benchmark}
To the best of our knowledge, there is no existing benchmark to evaluate grammar repair techniques. 
The one grammar repair paper~\cite{raselimo2021automatic} has introduced a tool that only targets Pascal grammars written by students that are not available. 
To collect more realistic faults, we prepared a benchmark primarily composed of \textit{real-world grammar faults} mined from GitHub, supplemented with grammars generated using white-box and black-box inference techniques, and from LLM-based specification mining. For real-world faults, we ran a \replaced{a script that searches GitHub commit messages for grammar fixes using keywords like ``broken grammar'', ``fix grammar'', ``grammar bug'', etc.}{GitHub query which searched for commits with a neutral grammar fix keyword (``broken grammar'', ``fix grammar'', ``grammar error'', etc.)} excluding specific keywords that would target our own rules (``missing rule'', ``removed alternative'', etc.).
\replaced{Because GitHub's search ranking changes over time, we ran the search five times and took the union. Of the 2,673 unique commits examined, 167 modified a declarative grammar file (ANTLR, Lark, EBNF, BNF, ABNF or PEG) in a non-merge commit. To balance manual effort, from this pool we hand-ported randomly chosen commits to Fandango until we reached 15, keeping commits whose grammar is free of host-language actions and whose fix is isolated to the grammar. Of the 15, we excluded one whose fault was a PEG ordering bug that an accept/reject oracle cannot observe.}{We further refined commits by those that modified at least one line of a grammar file, and required that there be a single parent commit (to have a reliable faulty grammar).
We further required that the grammar be portable to Fandango: we prepared porting programs from Lark, ANTLR, EBNF, and BNF formats.} The mining \replaced{script}{query} is included in the artifact.

\subsection{Research questions}
\begin{itemize}
    \item[\textbf{RQ1}] \textbf{How effective is GrammarTailor at fine-grained fault localization?}
    We evaluate \removed{for all the buggy grammars,} if the faulty nonterminal is correctly localized in the top-1, top-3, \added{or} top-5\removed{, or top-8} suspiciousness rank \removed{nonterminals} \added{for real-world grammars}. 
    \item[\textbf{RQ2}] \textbf{How many failing inputs are successfully handled after GrammarTailor repairs the grammar?}
    We see how many of the failing inputs (parsing and shouldn't, or not parsing and should) can be correctly handled by the repaired grammars.
    \item[\textbf{RQ3}]  \textbf{How is the precision and recall of the repaired grammars?}
    We test the candidate repaired grammar against a hidden golden grammar to see if it is a correct, or simply plausible repair.
    \item[\textbf{RQ4}] \textbf{How long does GrammarTailor take to repair grammars?}
    We assess the performance of GrammarTailor.
    \item[\textbf{RQ5}] \textbf{How does GrammarTailor fare on machine-generated grammars?}
    We assess how well GrammarTailor can address faults in grammars obtained with grammar-inference techniques.
    \item[\textbf{RQ6}] \added{\textbf{How effective is downstream fuzzing with the repaired grammars?} We assess if the input acceptance rate and SUT coverage changes with the repaired grammars.}
\end{itemize}

\subsection{Setup}

We set four rounds for both the loosen and tighten phases, and consider the top-8 suspicious rules as candidates. 
Each candidate grammar generates 10 inputs to use to probe the SUT as part of the tighten phase.
\replaced{For scoring, \textit{precision} is the fraction of 1,000 inputs sampled from a repaired grammar that the golden grammar parses; \textit{recall} is the fraction of 1,000 inputs sampled from the golden grammar that the repaired grammar parses.}{40 inputs (generated from the golden grammar) are used for the Recall$_{SUT}$ score.} 
We ran all experiments with a 30 minute timeout. 
The initial input sets of passing and failing inputs (parsing and shouldn't, and not parsing and should, resp. T and L in Table~\ref{tab:results-overview}) are generated from faulty and golden grammars.
\added{For the downstream fuzzing experiment, each SUT is fuzzed for a time budget of one hour, once with the initial grammar, once with the golden grammar (for reference), and once with the repaired grammar. To assess the quality of the repaired grammars and its impact on fuzzing, acceptance rate and coverage are measured for each run. To further investigate how well GrammarTailor can be incorporated into the fuzzing campaign, an additional run was performed encompassing both the repair and the fuzzing into the one hour budget.} 
\added{To account for non-determinism, we repeat the repair runs and also the fuzzing runs 10 times, and all reported $p$ values are from a MWU test with significance level $\alpha=0.05$.}
All experiments were performed on an Apple M2 Max with 64GB of RAM, running MacOS 26.5.1.

\subsection{Results}

\begin{table}[t]
  \centering
  \footnotesize
  \caption{Initial SBFL localisation of the known faulty rule on the real-world ports
  ; lower is more suspicious.}
  \label{tab:sbfl-localisation}
  \begin{tabular}{llrr}
    \toprule
    Subject & Direction & Node rank & \added{Rule rank}\\
    \midrule
    abstract\_interp & LOOSEN & 12 & \added{11} \\
    qsp\_rawcode & LOOSEN & 7 & \added{7} \\
    acl2\_float & LOOSEN & 2 & \added{6} \\
    arcane\_label & TIGHTEN & 2 & \added{2} \\
    eopl3 & LOOSEN & 1 & \added{1} \\
    md2latex & LOOSEN & 10 & \added{10} \\
    doenet & LOOSEN & 1 & \added{1} \\
    meshr\_anno & LOOSEN & 1 & \added{1} \\
    koral\_ops & TIGHTEN & 1 & \added{1} \\
    obsimath\_chain & LOOSEN & 3 & \added{3} \\
    type\_bridge & LOOSEN & 9 & \added{9} \\
    tatsu\_dedent & LOOSEN & 2 & \added{1} \\
    jsonscript & LOOSEN & 1 & \added{1} \\
    sppidea & TIGHTEN & 1 & \added{1} \\
    \midrule
    \multicolumn{4}{l}{\textit{Top-$k$ accuracy (aggregate subjects):}} \\
    \multicolumn{4}{l}{\quad node-level --- top-1: 6/14, top-3: 10/14, top-5: 10/14} \\
    \multicolumn{4}{l}{\quad \added{rule-level --- top-1: 7/14, top-3: 9/14, top-5: 9/14}}\\
    \bottomrule
  \end{tabular}
\end{table}

\subsubsection*{RQ1: How effective is GrammarTailor at fine-grained fault localization?}

\replaced{Here, consider Table~\ref{tab:sbfl-localisation}.
GrammarTailor ranks the faulty rule first on 6 of the 14 subjects and within the top three on 10 of them.
Rules with many alternatives tend to rank lower, since nearly every input exercises them, while purely structural rules rank higher.
A lower rank rarely prevents repair: of the four subjects where the faulty rule ranks seventh or lower, three still reach an F1 of 1.00 (Table~\ref{tab:results-overview}), by an equivalent repair in another rule (\texttt{abstract\_interp}) or in the faulty one (\texttt{md2latex}, \texttt{qsp\_rawcode}).}{
To answer this research question, consider Table~\ref{tab:sbfl-localisation}.
Aggregate results are available as the last row of the table.
We can see that over two thirds of the time, the faulty rule is in the top-5, which we argue is strong fault localization.
We observe that rules with multiple alternatives are often scored low, since they are present in nearly every input, and purely structural rules tend to score high. 
The fact that several cases where the faulty rule is not ranked highly, and yet we do manage to repair grammars meaningfully even in those cases (as we will show shortly), suggests that there are often multiple \textit{equivalent} mutations that can repair a faulty grammar; i.e., the true faulty rule does not need to be mutated to achieve a perfect repair. Nevertheless, for 40\% of the grammars, the faulty rule was correctly identified and ranked top-1 and for 66\% of the grammars top-3.}

\begin{table*}[t]
\centering
\footnotesize
\setlength{\tabcolsep}{2.4pt}
\renewcommand{\arraystretch}{1.1}
\caption{Results for the real-world faulty grammars. \added{Means over 10 repair runs. P/R: precision/recall. Faulty: the grammar before repair, F1 in italics. Bold: F1 above the faulty grammar's.} T/L: share of set-III/set-II inputs fixed. \added{Time: median, in seconds.}}
\begin{tabular}{@{}llrrc cc!{\hspace{5pt}} rrr!{\hspace{5pt}} rrr!{\hspace{5pt}} >{\columncolor{gray!12}}r>{\columncolor{gray!12}}r>{\columncolor{gray!12}}r!{\hspace{5pt}} r@{}}
\toprule
 & & & & & \multicolumn{2}{c!{\hspace{5pt}}}{Repaired} & \multicolumn{3}{c!{\hspace{5pt}}}{Faulty} & \multicolumn{3}{c!{\hspace{5pt}}}{LLM baseline} & \multicolumn{3}{>{\columncolor{gray!12}}c!{\hspace{5pt}}}{GrammarTailor} & \\
\cmidrule(lr){6-7} \cmidrule(lr){8-10} \cmidrule(lr){11-13} \cmidrule(lr){14-16}
Subject & Source & Rules & Prods & Fault & T & L & P & R & F1 & P & R & F1 & P & R & F1 & Time \\
\midrule
\multicolumn{17}{@{}l}{\textbf{Real-world faulty grammars}} \\
tatsu\_dedent & \texttt{\scriptsize neogeny/TatSu} & 19 & 23 & L & -- & 100\% & 1.00 & .65 & \textit{.79} & 1.00 & .75 & \textbf{.85} & 1.00 & 1.00 & \textbf{1.00} & 132 \\
sppidea & \texttt{\scriptsize SamG101-Developer/spp-idea} & 20 & 42 & T & 53\% & -- & .51 & 1.00 & \textit{.67} & .56 & 1.00 & \textbf{.72} & .75 & 1.00 & \textbf{.85} & 34 \\
md2latex & \texttt{\scriptsize ghostFaulted/markdown-to-latex} & 17 & 23 & L & -- & 100\% & 1.00 & .01 & \textit{.02} & .45 & .41 & .02 & 1.00 & 1.00 & \textbf{1.00} & 182 \\
abstract\_interp & \texttt{\scriptsize aleterraroli/abstract-interpreter} & 18 & 43 & L & -- & 100\% & 1.00 & .37 & \textit{.54} & .66 & .24 & .35 & .99 & 1.00 & \textbf{1.00} & 96 \\
qsp\_rawcode & \texttt{\scriptsize QSPFoundation/qsp} & 12 & 17 & L & -- & 100\% & 1.00 & .74 & \textit{.85} & Err & Err & Err & 1.00 & 1.00 & \textbf{1.00} & 766 \\
eopl3 & \texttt{\scriptsize dwayne/eopl3} & 18 & 26 & L & -- & 0\% & 1.00 & .73 & \textit{.85} & 1.00 & .52 & .68 & 1.00 & .73 & .85 & 719 \\
type\_bridge & \texttt{\scriptsize ds1sqe/type-bridge} & 27 & 49 & L & -- & 10\% & 1.00 & .62 & \textit{.76} & .90 & .57 & .68 & .96 & .66 & \textbf{.78} & 104 \\
doenet & \texttt{\scriptsize Doenet/temp\_tailwind} & 16 & 19 & L & -- & 0\% & 1.00 & .28 & \textit{.43} & .75 & .35 & \textbf{.45} & 1.00 & .28 & .43 & 288 \\
jsonscript & \texttt{\scriptsize Muvels/JsonScript} & 11 & 13 & L & -- & 100\% & 1.00 & .66 & \textit{.80} & .67 & .60 & .63 & .88 & 1.00 & \textbf{.94} & 69 \\
acl2\_float & \texttt{\scriptsize acl2/acl2} & 12 & 24 & L & -- & 100\% & 1.00 & .92 & \textit{.96} & .63 & .93 & .75 & 1.00 & 1.00 & \textbf{1.00} & 185 \\
koral\_ops & \texttt{\scriptsize kulics/koral} & 7 & 17 & T & 100\% & -- & .12 & 1.00 & \textit{.21} & .36 & 1.00 & \textbf{.41} & 1.00 & 1.00 & \textbf{1.00} & 49 \\
obsimath\_chain & \texttt{\scriptsize zarstensen/obsidian-latex-math} & 9 & 16 & L & -- & 100\% & 1.00 & .75 & \textit{.86} & 1.00 & 1.00 & \textbf{1.00} & 1.00 & 1.00 & \textbf{1.00} & 75 \\
meshr\_anno & \texttt{\scriptsize gprince/meshr-lang} & 12 & 15 & L & -- & 100\% & 1.00 & .05 & \textit{.09} & 1.00 & 1.00 & \textbf{1.00} & 1.00 & 1.00 & \textbf{1.00} & 88 \\
arcane\_label & \texttt{\scriptsize Devs-and-Dragons/ArcaneAuditor}$^1$ & 10 & 15 & T & 100\% & -- & .55 & 1.00 & \textit{.71} & .48 & .90 & .63 & .53 & 1.00 & .70 & 19 \\
\bottomrule
\end{tabular}
\label{tab:results-overview}
\end{table*}

\added{Rule-level localisation ranks the faulty rule first slightly more often (7/14 vs.\ 6/14), while node-level localisation places it in the top three more often (10/14 vs.\ 9/14).
Since our mutations apply to several top-ranked rules rather than only the first, top-3 matters more than top-1.} 
\added{Node-level FL mainly helps with faults that sit in a single alternative of a rule whose other alternatives the passing inputs also exercise: in \texttt{acl2\_float}, node-level scoring moves the fault from rank 6 to 2. When the faulty rule has a single alternative or the whole rule is faulty, both levels rank it roughly the same.}

\vspace{6pt}
\paragraph*{Takeaway}
\replaced{GrammarTailor ranks the faulty rule within the top three for 10 of 14 subjects, and where it ranks it lower, repair usually succeeds anyway.}{
GrammarTailor's SBFL ranks true faults highly in the majority of cases.}
\vspace{6pt}

\subsubsection*{RQ2: How many failing inputs are successfully handled after GrammarTailor repairs the grammar?} 

\replaced{Here,}{For this research question,} consider the ``Repaired'' columns in Table~\ref{tab:results-overview}. 
\added{The repaired grammar handles every failing input on 10 of the 14 subjects.} 

\replaced{In}{First, we discuss} \added{all but three} cases where grammar loosening was required \removed{(all but \texttt{sppidea}, \texttt{koral\_ops}, and \texttt{arcane\_label})}\replaced{, all inputs requiring loosening were successfully parsed in the repaired grammar.}{
In all but one case, all inputs requiring grammar loosening were successfully parsed in the repaired grammar.}
\added{Successfully repaired faults include missing or spurious alternatives, missing optional elements, missing repetition of a symbol, and too-narrow or too-broad character classes. This includes repairs where a fix must be applied at several sites, which the tool composes from individual repairs \added{(e.g., in \texttt{qsp\_rawcode})}.}

\replaced{This highlights the importance of the loosening phase and mutation operators that make a grammar more permissive.}{
This highlights the importance of the loosening phase with the dedicated mutation operators to make the grammar more permissive.} 
\replaced{For example, in \texttt{tatsu\_dedent} the faulty separator \texttt{<dedent>} consumes an extra character; where the developer removed it, GrammarTailor lets a rule end at a plain line end one level up, which accepts the same language:}{For example, in \texttt{tatsu\_dedent}, the faulty grammar had a production (a separator) that was consuming an extra character.
Specifically:}

{\footnotesize
\begin{verbatim}
<endrule> ::= <dedent>         # faulty
<endrule> ::= <dedent> | <eol> # repaired
\end{verbatim}
}

This repair allowed the failing input \texttt{a = 'x'\textbackslash nb = 'y'} to parse.
\replaced{In \texttt{acl2\_float}, a trailing symbol of a float suffix must become optional; where the developer marked it optional, GrammarTailor adds the alternative without it:}{Another interesting case is \texttt{type\_bridge}, where our approach was able to create a repair by composing two mutations to add an optional nonterminal to a production:}

{\footnotesize
\begin{verbatim}
# faulty
<floating_suffix> ::= <f> | <l> | <f> <fsize> <fx>
# repaired
<floating_suffix> ::= <f> | <l> | <f> <fsize> <fx>
                    | <f> <fsize>                     
\end{verbatim}
}

\removed{One of the inputs requiring loosening contains the snippet \texttt{plays employment:employee @card(1..2);}, which requires \texttt{<c\_suffix>} to be an option; and since there are passing inputs that have no such suffix, it had to be optional.}

Even when loosening alone is required, the SUT and the tightening phase help prevent too-general (plausible) fixes from being reported.
One can also \textit{start} in the tightening phase if desired, which was the case in \texttt{sppidea}, \texttt{koral\_ops}, and \texttt{arcane\_label}.
In \texttt{koral\_ops}, three now-unsupported terminals (operators in a binop-style rule) needed to be removed, which was cleanly performed.

\added{Faults requiring coordinated edits \textit{where a first edit breaks the grammar (less parsing) before fixing it again} are a limitation of requiring monotonic improvements to the grammar (e.g. in \texttt{doenet}).}
Some other partial cases:
\begin{itemize}
    \item \texttt{eopl3}: this was an S-expression-like grammar. The grammar fault is that variadic arguments were disallowed: \texttt{`(' <expr> `)'} in the faulty grammar, \texttt{`(' <expr> (` ' <expr>)* `)'} in the fixed grammar.
    \replaced{Reaching this fix would require intermediate imperfect grammars that cause parse failures.}{Our repetition insertion mutation does not consider sequences of nonterminals, only single symbols.}
    \item \texttt{sppidea}: this was a missed tighten case, where four alternatives needed to be removed from a production, but instead the offending reference to that production was switched with one that was slightly less permissive, but not fully broad, resulting in an imperfect score.
\end{itemize}

\paragraph*{\added{Manual Validation}}
\added{Because two grammars can describe the same language differently, we also compared each repaired grammar with the developer's fix by hand (Table~\ref{tab:repair-outcomes}).
Six repairs accept the same language as the fix, one of them identical to it, and two more over-accept some inputs; three change a different rule than the developer did yet still raise F1, and three leave the fault partly in place.}

\vspace{6pt}
\paragraph*{Takeaway}
GrammarTailor produces plausible patches for many different grammar faults, highlighting the importance of both the loosening and tightening phase with their dedicated grammar transformations.
\vspace{6pt}

\subsubsection*{RQ3: How is the precision and recall of the repaired grammars?}

\replaced{Here,}{For this research question,} consider the ``Prec.'', ``Recall'', and ``F1'' columns in Table~\ref{tab:results-overview}.
\replaced{H}{A h}igh precision \replaced{can}{would} be achieved with surgical patches which introduce only the set of nonterminals that are missed, resulting in low recall, \replaced{and}{.
On the other hand,} overly general patches \replaced{can}{would} yield high recall \replaced{with}{, yet have} low precision.
Thus, a good balance is achieved with a high F1 score, which is measured based on both precision and recall.
A high F1 score indicates high fidelity between the language described by the grammar and accepted by the SUT (or, by the golden grammar). 

\begin{table}[t]
\centering
\footnotesize
\setlength{\tabcolsep}{4pt}
\caption{\added{Manual validation of repaired grammars for the 14 real-world subjects, compared with the developers' fixes.}}
\label{tab:repair-outcomes}
\begin{tabular}{@{}lrp{0.5\columnwidth}@{}}
\toprule
Repaired grammar & \# & Subjects \\
\midrule
Identical to the fix & 1 & \raggedright \texttt{koral\_ops} \tabularnewline
Same language & 5 & \raggedright \texttt{md2latex}, \texttt{acl2\_float}, \texttt{meshr\_anno}, \texttt{tatsu\_dedent}, \texttt{obsimath\_chain} \tabularnewline
Over-accepts a few inputs & 2 & \raggedright \texttt{qsp\_rawcode}, \texttt{sppidea} \tabularnewline
Change in another rule & 3 & \raggedright \texttt{jsonscript}, \texttt{type\_bridge}, \texttt{abstract\_interp} \tabularnewline
Incomplete change & 3 & \raggedright \texttt{arcane\_label}, \raggedright \texttt{doenet}, \texttt{eopl3} \tabularnewline
\bottomrule
\end{tabular}
\end{table}

\added{We see that on average, repair raises precision from 0.87 to 0.94, recall from 0.63 to 0.91, and F1 from 0.61 to 0.90; GrammarTailor repairs close the F1 gap between faulty and golden grammars by 73\%}.
\added{We manually validated the repaired grammars, and results are summarized in Table~\ref{tab:repair-outcomes}.
Six accept the same language as the golden grammar, and two more over-accept only a few inputs.
Even in the three cases where the change is in another rule, the F1 score of the repaired grammar is improved after repair.}
Note that one of these subjects had two faults in the grammar: \texttt{type\_bridge}, which was missing a suffix on two rules.

One notable outlier is \texttt{arcane\_label}: here, the correct patch was to remove an entire rule \removed{(a labeled statement)}, but instead the rule got mangled by only removing \replaced{part of the}{the label from} the rule.
Consequently, any statement starting with a colon would be accepted \added{(and also produced)} by the grammar \removed{(and so produced from the grammar)} and not accepted by the SUT; \replaced{this results in a low precision score for this subject.}{
The particular challenge here is that removing the label part of the rule caused proper parsing of the failing inputs, it resulted in the grammar being able to create statements pre-pended with a colon, which causes the repaired grammar to generate a lot of junk that the SUT rejects (hence, low precision).}

\added{When comparing GrammarTailor with the LLM baseline, we argue that the overall lower precision, recall, and F1 score from the LLM baseline indicates the need for a dedicated repair tool. 
On average, GrammarTailor's candidates reach a precision of 0.94, recall of 0.91 and F1 of 0.90, against 0.78, 0.78 and 0.72 for the baseline.
It is also important to mention that for \texttt{obsimath\_chain} and \texttt{arcane\_label}, the repaired grammars from the LLM baseline were identical to the official fixes available on GitHub. Thus, high F1 scores do not mean that an LLM is capable of effectively repairing faulty grammars but merely that it has some knowledge about existing grammars. 
We compared with an LLM baseline as no other general-purpose grammar repair tool is available.}

\vspace{6pt}
\paragraph*{Takeaway}
Grammars repaired by GrammarTailor tend to be correct patches with good precision and recall.
\vspace{6pt}

\subsubsection*{RQ4: \replaced{How long does GrammarTailor take to repair grammars?}{How long does it take to repair grammars using GrammarTailor?}}

\removed{For this research question, consider the ``Time (s)'' column in Table~\ref{tab:results-overview}.} 
Overall, all the grammars we tested were repaired in \replaced{about 200s}{106.29s} on average, \added{median of about 100s, as reported in the ``Time (s)'' column in Table~\ref{tab:results-overview}.}
\replaced{Notable outliers are \texttt{qsp} and \texttt{eopl3}, which require several rounds of loosening.}{The notable outlier is \texttt{doenet}, which requires several rounds of loosening to build up a composite fix.}
Most of the time is spent parsing inputs, and Fandango uses an Earley parser, which is slow even though it is implemented in C++.
Notably, Earley parsers do not handle ambiguity very well, and some of our mutations introduce ambiguity (e.g., by repeating and lightly mutating alternatives).
Regardless, for the grammars we studied, GrammarTailor runs relatively quickly.

\vspace{6pt}
\paragraph*{Takeaway}
GrammarTailor runs in a moderate time, and can repair faults quickly in real-world grammars.
\vspace{6pt}

\subsubsection*{RQ5: How does GrammarTailor fare on machine-generated grammars?}

\replaced{In inferred grammars, the technique itself introduces the faults rather than a developer: white-box inference (like Stalagmite~\cite{bettscheider2025inferring}) follows the parser's control flow and over-accepts, black-box inference (like Arvada~\cite{kulkarni2021learning}) can overfit and under-accepts, and LLM inference from a specification (like AUTOSPEC~\cite{liu2025synthesizing}) does both.}{For this research question, consider Table~\ref{tab:results-inferred}.}

\paragraph{White-box}
\replaced{
For Stalagmite subjects, on \texttt{tinyc}, GrammarTailor restricts the admitted identifier names and raises F1 from 0.90 to 0.97.
\texttt{cjson} and \texttt{calc} show two limits.
On \texttt{cjson}, few strings sampled from the faulty grammar are invalid JSON (zero to five per run), so the repair has little evidence of the over-acceptance; its edit raises F1 on three runs and lowers it on three, leaving the mean at 0.93.
On \texttt{calc}, the closing parenthesis belongs to the rule ending a sum instead of being matched with the opening one; correcting this takes three coordinated edits, the first of which alone breaks valid inputs, so no repair step passes and F1 stays at 0.66.
The LLM baseline repairs both (0.96 on \texttt{cjson}, 1.00 on \texttt{calc}): all generated \texttt{calc} grammars are identical but different from our golden grammar, and JSON is a well-known format that an LLM has a lot of knowledge about. Since \texttt{calc} is a commonly used example to introduce grammars, many variations are available online to an LLM.}{
White-box techniques infer a grammar from program source code, and the Stalagmite tool captures the parser's control flow and emits that as a grammar.
These approaches typically yield a too-permissive grammar.
For \texttt{tinyc} and \texttt{cjson}, the faulty grammars were cleanly repaired with GrammarTailor; the \texttt{tinyc} fault was defect on admitted identifier names, and for \texttt{cjson} the fault was on how floating point numbers are formatted.
On the other hand, the \texttt{calc} grammar was a challenge.
In the case of \texttt{calc}, closing parens are part of the ``parse sum exit'' rule, and \textit{not} matched with the opening paren as one would expect in a hand-written grammar.
Multiple non-local and non-monotonic repairs would be required for our approach to correctly repair this grammar; the overall structure of the grammar is too general.
One size outlier is \texttt{cjson}, which has three nonterminals that enumerate hundreds of literal alternatives.}

\paragraph{Black-box}
\replaced{Arvada infers a grammar from example inputs alone; given few examples, it produces grammars that accept too little.
GrammarTailor repairs \texttt{while\_u} in every run, raising recall from 0.78 to 1.00.
\texttt{arith\_u} is faulty in both directions: it places operators too restrictively and does not match parentheses.
Repair fixes the first, raising recall from 0.83 to 0.96, but not the second, and precision drops slightly (0.90 to 0.87), for an F1 of 0.91 against 0.87 before.
GrammarTailor's ten repairs of \texttt{arith\_u} are also consistent, ranging from F1 0.82 to 0.93 (SD 0.03), while the LLM baseline's ten attempts range from 0.24 to 1.00 (SD 0.27) and average 0.83, below the faulty grammar's F1 of 0.87.}{Black-box techniques infer a grammar from examples, without looking at the source code, and typically yield too-restrictive grammars, overfit to the samples.
For this experiment, we deliberately held back input from Arvada when synthesizing grammars, resulting in incomplete grammars.
We then introduced inputs obtained from the golden grammar and ran GrammarTailor, which managed to repair the grammar to accept those inputs, resulting in a grammar with perfect F1 score.
The \texttt{arith\_u} case is notable, as the grammar was both too permissive, and too strict; the inferred grammar did not correctly match parens, and the placement of arithmetic operators was too restrictive.
GrammarTailor managed to recover both of these faults, though it did take some time to repair this grammar.
The challenge here was not due to the size of the grammar, instead due to a collection of mutually-recursive and ambigious rules which expose the pathological performance of Fandango's Earley parser.}

\paragraph{LLM-inferred}
\replaced{The AUTOSPEC~\cite{liu2025synthesizing} tool infers protocol grammars~\cite{liggesmeyer2025protocol} directly from an RFC specification. 
We use 20 faulty variants produced by AUTOSPEC for \removed{each of a} \texttt{pop3} and \removed{an} \texttt{imap}, \removed{grammar, each differing from the reference grammar in one or two places.} summarized in the last rows of Table~\ref{tab:results-inferred}.
Repair raises F1 from 0.11 to 0.48 on \texttt{pop3} and from 0.20 to 0.38 on \texttt{imap}, carried by recall: before repair, 15 \texttt{pop3} and 13 \texttt{imap} variants reject nearly every valid conversation; after repair, recall is 0.86 and 0.90, and 14 and 15 variants accept every sampled conversation.
Precision is comparatively low (0.43 and 0.31) because the mail server SUT \textit{answers most over-general commands normally} and never judges the server's side of the conversation, so nothing penalises a repair that restores the conversations by widening a rule many messages share.
The LLM baseline, given only the protocol's name, scores higher (F1 0.93 and 0.88): for protocols specified in widely published standards, it can restore the specified rule without any evidence.
Our LLM baseline uses \texttt{gpt-6 sol}, while AUTOSPEC used \texttt{gpt-4}, which may explain the gap between the faulty AUTOSPEC grammars and the LLM baseline. Also, AUTOSPEC's artifact is public and potentially known by the LLM.
GrammarTailor needs no specification, only conversations and a server, and its repairs already make the server testable (RQ6).}
{A recent paper introduced AUTOFAN~\mbox{\cite{liu2025synthesizing}}, which infers protocol grammars~\mbox{\cite{liggesmeyer2025protocol}} directly from an RFC specification. The approach is two-fold: an LLM-based approach to synthesize a protocol grammar, then an LLM-guided repair phase to iteratively repair the grammar. In this experiment, we tried GrammarRepair on a set of curated grammars with faults emulating those that were observed in the initial faulty grammars synthesized by AUTOFAN. We prepared twenty fault variants for inferred \texttt{pop3} and \texttt{imap} grammars, generated sets of passing/failing inputs as per our evaluation methodology, and ran GrammarTailor.
Overall, all but one \texttt{pop3} variant were fixed completely, and all \texttt{imap} were save the one vacuous case, where the fault was a swapped, \textit{but equivalent}, nonterminal.
The language in the latter case was equivalent in both the faulty and golden grammar, hence vacuous.
The failure in \texttt{pop3} was an inverted symbol pair, which was not successfully repaired.
All variants of \texttt{imap} scored perfectly, though there was one notable case (marked \textit{vacuous}) where the variant swapped one equivalent nonterminal for another which did not change the grammar in a meaningful way.}

\begin{table*}[t]
\centering
\footnotesize
\setlength{\tabcolsep}{3pt}
\renewcommand{\arraystretch}{1.1}
\caption{Results on inferred grammars. \added{Means over 10 repair runs. P/R: precision/recall. Faulty: the grammar before repair. Bold: F1 above the faulty grammar's.} T/L: share of set-III/set-II inputs fixed. \added{Time: median, in seconds.} Protocols: means over 20 variants.}
\begin{tabular}{@{}llrrc cc!{\hspace{5pt}} rrr!{\hspace{5pt}} rrr!{\hspace{5pt}} >{\columncolor{gray!12}}r>{\columncolor{gray!12}}r>{\columncolor{gray!12}}r!{\hspace{5pt}} r@{}}
\toprule
 & & & & & \multicolumn{2}{c!{\hspace{5pt}}}{Repaired} & \multicolumn{3}{c!{\hspace{5pt}}}{Faulty} & \multicolumn{3}{c!{\hspace{5pt}}}{LLM baseline} & \multicolumn{3}{>{\columncolor{gray!12}}c!{\hspace{5pt}}}{GrammarTailor} & \\
\cmidrule(lr){6-7} \cmidrule(lr){8-10} \cmidrule(lr){11-13} \cmidrule(lr){14-16}
Subject & Source & Rules & Prods & Fault & T & L & P & R & F1 & P & R & F1 & P & R & F1 & Time \\
\midrule
\multicolumn{17}{@{}l}{\textbf{Stalagmite (white-box inference)}} \\
tinyc & \texttt{Stalagmite} & 32 & 119 & T & 93\% & -- & .81 & 1.00 & \textit{.90} & .81 & 1.00 & .90 & .94 & 1.00 & \textbf{.97} & 47 \\
cjson & \texttt{Stalagmite} & 45 & 687 & T & 78\% & -- & .86 & 1.00 & \textit{.93} & .94 & .99 & \textbf{.96} & .88 & .99 & .93 & 64 \\
calc & \texttt{Stalagmite} & 22 & 54 & T & 8\% & -- & .49 & 1.00 & \textit{.66} & 1.00 & 1.00 & \textbf{1.00} & .49 & 1.00 & .66 & 30 \\
\midrule
\multicolumn{17}{@{}l}{\textbf{Arvada (black-box inference)}} \\
while\_u & \texttt{Arvada} & 17 & 38 & L & -- & 100\% & 1.00 & .78 & \textit{.88} & .94 & .95 & \textbf{.95} & 1.00 & 1.00 & \textbf{1.00} & 189 \\
arith\_u & \texttt{Arvada} & 19 & 68 & T + L & 38\% & 48\% & .90 & .83 & \textit{.87} & .86 & .89 & .83 & .87 & .96 & \textbf{.91} & 2064 \\
\midrule
\multicolumn{17}{@{}l}{\textbf{Protocol grammars (LLM inference)}} \\
pop3 (20 variants) & \texttt{protocol} & 34 & 37 & mixed & -- & 91\% & .14 & .12 & \textit{.11} & .97 & .95 & \textbf{.93} & .43 & .86 & \textbf{.48} & 158 \\
imap (20 variants) & \texttt{protocol} & 40 & 61 & mixed & -- & 98\% & .40 & .24 & \textit{.20} & .92 & .92 & \textbf{.88} & .31 & .90 & \textbf{.38} & 477 \\
\bottomrule
\end{tabular}
\label{tab:results-inferred}
\end{table*}

\vspace{6pt}
\paragraph*{Takeaway}
\replaced{GrammarTailor repairs faults from all three inference techniques in either direction: tightening the over-accepting white-box grammars, loosening the under-accepting black-box ones, and both for inferred protocols.}{GrammarTailor shows promise in repairing various flavours of machine-generated grammars.}
\vspace{6pt}

\subsubsection*{\added{RQ6: How effective is downstream fuzzing with the repaired grammars?}}

\begin{table}[t]
\centering
\footnotesize
\setlength{\tabcolsep}{2.5pt}
\renewcommand{\arraystretch}{1.1}
\caption{\added{SUT line coverage relative to the buggy grammar after 1\,h of fuzzing (median of 10 runs). $=$: not significant ($p \geq 0.05$). Parsed inputs: lines reached by inputs the SUT parses. Protocols: geometric mean over variants (variants up/down).}}
\begin{tabular}{@{}l rr rr rrr@{}}
\toprule
 & \multicolumn{2}{c}{All inputs} & \multicolumn{2}{c}{Parsed inputs} & \multicolumn{3}{c}{Accept rate (\%)} \\
\cmidrule(lr){2-3} \cmidrule(lr){4-5} \cmidrule(lr){6-8}
Subject & Rep. & Gold. & Rep. & Gold. & Buggy & Rep. & Gold. \\
\midrule
\multicolumn{8}{@{}l}{\textbf{Real-world grammars, tightening (T)}} \\
sppidea & $-$13\% & $-$13\% & = & = & 51 & 69 & 100 \\
koral\_ops & $-$14\% & $-$14\% & $-$7\% & $-$7\% & 12 & 100 & 100 \\
arcane\_label & = & $-$2\% & = & = & 53 & 53 & 82 \\
\midrule
\multicolumn{8}{@{}l}{\textbf{Real-world grammars, loosening (L)}} \\
tatsu\_dedent & = & = & = & = & 46 & 46 & 46 \\
md2latex & = & = & = & = & 100 & 100 & 100 \\
abstract\_interp & = & = & = & = & 100 & 99 & 100 \\
qsp\_rawcode & +9\% & = & = & = & 100 & 100 & 100 \\
eopl3 & = & +0.5\% & = & +0.5\% & 100 & 100 & 100 \\
type\_bridge & = & = & = & = & 100 & 97 & 100 \\
doenet & = & +5\% & = & +6\% & 50 & 50 & 50 \\
jsonscript & +0.4\% & = & +3\% & +0.2\% & 91 & 81 & 94 \\
acl2\_float & = & = & = & = & 100 & 100 & 100 \\
obsimath\_chain & = & = & = & = & 83 & 64 & 76 \\
meshr\_anno & +26\% & +26\% & +24\% & +24\% & 100 & 95 & 90 \\
\midrule
\multicolumn{8}{@{}l}{\textbf{Stalagmite (white-box inference)}} \\
tinyc (T) & = & +5\% & +8\% & +12\% & 34 & 47 & 100 \\
cjson (T) & $-$0.7\% & $-$8\% & = & $-$12\% & 41 & 41 & 100 \\
calc (T) & = & $-$6\% & = & = & 49 & 49 & 98 \\
\midrule
\multicolumn{8}{@{}l}{\textbf{Arvada (black-box inference)}} \\
while\_u (L) & = & = & = & = & 100 & 100 & 100 \\
arith\_u (T+L) & = & $-$6\% & = & = & 88 & 88 & 100 \\
\midrule
\multicolumn{8}{@{}l}{\textbf{Protocol grammars (LLM inference)}} \\
pop3 (mixed) & +31\% & +44\% & +48\% & +66\% & 2 & 35 & 77 \\
 & {\scriptsize 14$\uparrow$\,1$\downarrow$} & {\scriptsize 15$\uparrow$\,5$\downarrow$} & {\scriptsize 16$\uparrow$\,0$\downarrow$} & {\scriptsize 17$\uparrow$\,3$\downarrow$} & & & \\
imap (mixed) & +25\% & +72\% & +72\% & +147\% & 0 & 11 & 100 \\
 & {\scriptsize 9$\uparrow$\,1$\downarrow$} & {\scriptsize 14$\uparrow$\,4$\downarrow$} & {\scriptsize 12$\uparrow$\,0$\downarrow$} & {\scriptsize 14$\uparrow$\,2$\downarrow$} & & & \\
\bottomrule
\end{tabular}
\label{tab:fuzzing}
\end{table}

\added{Each SUT is fuzzed for one hour with the faulty, repaired, and golden grammar, and once also with the repaired grammar counting the repair time against the fuzzing budget.
A grammar fault does not always change what fuzzing reaches: the faulty and golden grammars differ significantly in coverage on 10 of the 19 subjects ($p<0.05$).
On the other 9, even the golden grammar leaves coverage where it was, so an unchanged result is what a correct repair should produce there.}

\begin{figure}
    \centering
    \includegraphics[width=0.95\linewidth]{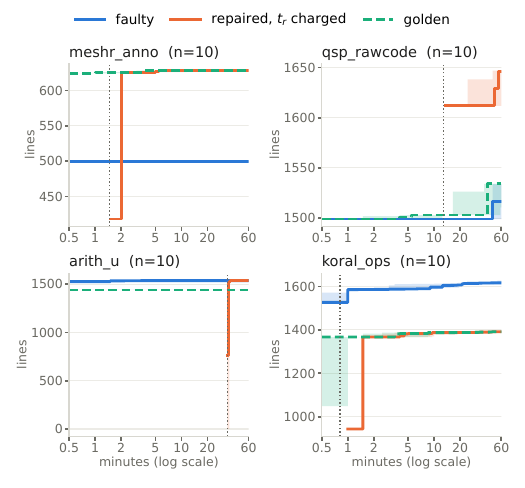}
    \caption{\added{Coverage over time for select subjects.}}
    \label{fig:coverage-over-time}
\end{figure}

\added{On all six subjects where the repaired grammar changes coverage significantly, the golden grammar changes it in the same direction (Figure~\ref{fig:coverage-over-time}).
Losses come from faulty grammars producing inputs the SUT rejects, which reach error-handling code.
Counting only inputs the SUT parses removes this effect: the repaired grammar's coverage is then within 1\% of the golden grammar's on 15 of 19 subjects.}

\paragraph*{\added{Acceptance vs.\ coverage}}
\added{Acceptance and coverage move in opposite directions depending on the fault (note the grouping by fault type in Table~\ref{tab:fuzzing}).
A grammar that needs loosening is too narrow: the SUT accepts nearly all of its inputs, but it misses inputs the SUT can handle, so repair lowers acceptance and raises coverage (\texttt{meshr\_anno}: acceptance 100\% to 95\%, coverage 499 to 628 lines, the golden grammar's value).
A grammar that needs tightening is too broad: many of its inputs are rejected and exercise error-recovery code, so repair raises acceptance and lowers coverage (\texttt{koral\_ops}: 12\% to 100\%, 1,616 to 1,391 lines, the golden grammar's value).
Neither metric alone shows whether a grammar improved; moving both toward the golden grammar does.}

\paragraph*{\added{Protocols}}
\added{For the protocols, repair raises the Dovecot server's acceptance and coverage together: coverage by 31\% on pop3, where 14 of the 20 variants gain, and by 25\% on imap (9 of 20), with acceptance rising from 2\% to 35\% and from 0\% to 11\%.
A protocol fault typically breaks the conversation early, so the server code behind it stays unreached; repair lifts seven pop3 variants from about 1,000 to 2,000 lines, and one imap variant from 924 to 3,964.
Repair recovers part of the golden grammar's gain (44\% on pop3, 72\% on imap), consistent with the partial F1 recovery in Table~\ref{tab:results-inferred}.}

\paragraph*{\added{Charging Repair Time}}
\added{Charging repair time against the fuzzing budget changes nothing in Table~\ref{tab:fuzzing}.}

\vspace{6pt}
\paragraph*{\added{\textit{Takeaway}}}
\added{Repair moves fuzzing toward the golden grammar: on inputs the SUT parses, the repaired grammar reaches the golden grammar's coverage on 15 of 19 subjects, and on protocols it raises coverage and acceptance together.}

\section{Limitations and Threats to Validity}
\label{sec:limitationsandthreats}

\paragraph{Real-World Subject Bias}

It is possible that our real-world subjects are not representative of all grammars.
To mitigate this and balance the need to obtain reliable pairs of grammars (broken and fixed) without internal bias, we crafted queries that do not specify the \textit{type} of change in the grammar. 

\paragraph{\replaced{Applying}{Incomplete} Mutation Set}

There are some extended grammar features that we do not handle, like PEG ordering and terminal priority, as these are not \removed{things} in Fandango.
\replaced{In theory the combination of our existing mutation set can achieve all the required transformations to repair grammars. However, our current pipeline requires monotonic improvements which prevents sequences of mutations where a first mutation ``breaks'' the grammar and prevents parsing valid inputs, even if this step is required to add other nonterminals or terminal symbols into the faulty rule. Nevertheless, our results on real-world and generated grammars indicate that most of the time, the mutation set can be repeatedly applied to achieve the required transformation to fix the fault. }{It is also possible that our set of mutations is not broadly representative of all mutation patterns. Our results on the real-world candidates, as well as machine-generated grammars, namely our ability to handle a wide variety of fault patterns, indicates that the set is quite broad.}
Moreover, none of our fix patterns are specific to Fandango, and so they can be adapted to other grammars.
We believe that handling extended features and developing more mutations is promising future work.

\paragraph{Handling Language Shifts}

While we could repair some incomplete black-box and white-box machine generated grammars,  \replaced{if grammars are not a (relatively) precise and accurate depiction of the language, then our approach will struggle to repair them.}{there are many that are out of reach of our current mutation set.
We do not believe this is a limitation of our approach necessarily, but rather a separate and interesting problem.
If grammars are not a (relatively) precise and accurate depiction of the language, then our approach will struggle to repair them.}
In the white-box case, we saw that the grammars (at least, those obtained with Stalagmite) follow the \textit{control flow} of the program, which does not always map cleanly to the accepted language.
\removed{In the black-box case, }Without sufficient examples, black-box techniques will introduce productions with hundreds of alternatives which also do not capture the language. 
\replaced{Human-written grammars, which follow the intended language closely, suit our approach best.}{
Human-written and LLM-generated grammars seem to hit the sweet-spot for our approach, as they appear to be representative of the intended language.}

\paragraph{\added{Oracle Strictness}}
\added{GrammarTailor guards against over-general repairs by generating inputs from candidate grammars and checking them against the SUT.
This guard is only as strict as the system: a parser that rejects malformed inputs judges candidates well, while a server that answers most well-formed but wrong requests normally, as the mail server in our protocol experiments does, lets over-general repairs pass.}

\removed{\paragraph{Earley Parser}}

\removed{Most of the time spent by our approach is on \textit{parsing} inputs, which is limited heavily by Fandango's Earley parser, which has polynomial complexity (worst case $O(n^3)$), which is exacerbated when grammars are ambiguous.
Many white-box and black-box generated grammars are highly ambiguous, and the mutations we apply can also introduce ambiguity (e.g., duplicating and restricting an alternative), which causes performance to degrade.
Nevertheless, we believe our results show that, in spite of such challenges, GrammarTailor can repair faults quickly in most cases.
Earley parsing has its advantages, as we can explore multiple simultaneous possible parses at once, which may help repair.
}

\section{Related Work}
\label{sec:related}

\replaced{Automated program repair (APR) has been a topic of research for quite some time.}{
Repairing software has been investigated in the context of automatically repairing program code for decades.} Many well known techniques have been developed for automatically generating patch candidates~\cite{le2011genprog, wen2018context, xuan2016nopol}. 
\replaced{M}{In automated program repair (APR), m}any techniques follow the \emph{heuristic repair} strategy which employs a generate and test methodology, where mutations are performed on the Abstract Syntax Tree to generate patch candidates. In the APR community other repair strategies like constraint-based repair~\cite{nguyen2013semfix,mechtaev2016angelix} have emerged to address the search space explosion of mutants. Nevertheless, many heuristic based, and more precisely template-based program repair~\cite{liu2019tbar,koyuncu2020fixminer} remained state-of-the-art techniques. Program repair has also been studied by leveraging a reference implementation to provide guidance towards semantic correctness~\cite{mechtaev2018semantic}. Semantic correctness being essential, our approach leverages the SUT which can also be simulated by a reference ``golden'' grammar to guide our tightening phase.

There is \added{comparatively} little work in grammar repair.
\replaced{A}{Specifically, a} Gfixr~\cite{raselimo2021automatic} tool was introduced which automatically repaired faulty Pascal grammars written by students, and unfortunately the tool was not publicly accessible.
Similarly for fault localization, one work~\cite{raselimo2024spectrum} studies the feasibility of applying a derived form of SBFL to localizing faults in grammars. However, they do not leverage fine-grained parse progress information and feedback from the SUT to perform two separate rounds of FL based on the fault type. 
\added{AUTOSPEC~\cite{liu2025synthesizing}, which produced some of the faulty grammars in our evaluation, is specifically designed for protocol grammars~\cite{liggesmeyer2025protocol} and cannot be used to infer or repair more traditional grammars.}

Grammars have been used in software engineering for decades, starting with grammars for programming languages~\cite{backus1960report} using the Backus-Naur Form (BNF) form and shortly after as parser generators~\cite{parr1995antlr}. ANTLR~\cite{parr1995antlr} grammars have been around for several decades and are still used. Current grammar-based fuzzing tools still often rely on antlr grammars (Grammarinator~\cite{hodovan2018grammarinator}, Superion~\cite{wang2019superion} or on a custom context-free grammar (CFG)~\cite{cremers1975context} notations such as the Fandango Fuzzer~\cite{zamudio2025fandango}, LangFuzz~\cite{holler2012fuzzing}, and Nautilus~\cite{aschermann2019nautilus}. 
While all formats have some variations in their features, the basics of a grammar remain the same. \replaced{GrammarTailor's mutations operate on these basics (alternatives, sequences, repetition, and character classes) and could be ported to other formats; we implement and evaluate it on Fandango grammars,}{With all the grammars sharing the same basics, our work can be applied to fix grammars initially written in different formats. Nevertheless, in our approach we leveraged the Fandango notional,} since the Fandango Fuzzer has shown recent success in fast and diverse grammar-based fuzzing~\cite{zamudio2026constraint,crump2025high}.
Nevertheless, independent of which CFG formalism is used, grammars can quickly become ambiguous, a recent study~\cite{lee2026grammar} investigated how to soundly repair grammars with
ambiguities, by taking examples that encode the user’s preferred ways of resolving ambiguities and resolving them all in a single Tree Automata (TA).

\replaced{As we saw in RQ6, input acceptance and system coverage tend to move in opposite direction as a specification changes.}{Since the software engineering community relies on diverse and relevant test inputs that follow a software's input specification, the inputs generated by a fuzzer might not be sufficient to fully test software.} 
\replaced{Tools like}{Thus,} AFLRepair~\cite{bendrissou2024syntactic} has been introduced to randomly mutate valid inputs in order to maintain syntactic validity while covering new parts of the software. In this context, the inputs were not wrong per se, but insufficient to fully test a system. This work, highlights the importance of applying mutations to inputs and their specification to improve the diversity. Leveraging mutations to make the grammar more permissive is what we do in the loosening phase. However, to avoid an explosion of mutants that become semantically \replaced{invalid}{unvalid} and not accepted by the SUT anymore, we added the tightening phase to our approach.
Another study applied mutations to the grammar to intentionally slightly break it to produce slightly invalid inputs to find bugs~\cite{bendrissou2025grammar}. However, this study primarily focused on producing slightly invalid inputs and assumes that a perfect grammar is available. Thus, this study highlight the potential of grammar mutation but does not address the challenge that most mined, generate, and even manually written grammars are incorrect. 
To the best of our knowledge, we are the first to address the challenge of automatically repairing mined, generated, and human written grammars while taking inspiration from established techniques from the software engineering community.

\section{Conclusion}
\label{sec:conclusion}

In this work we presented GrammarTailor, a novel approach to automatically repair faulty grammars. 
Through the two phases of our approach, we are able to fix grammars that are unable to parse valid inputs during a \textit{loosening} phase, as well as repair overly permissive grammars leveraging the feedback of the SUT in a \textit{tightening} phase. 
We implemented a derived form of SBFL to also take into consideration the parse progress of valid inputs that the faulty grammar couldn't parse for the loosening phase; and for the tightening phase, SBFL was extended by investigating inputs produced by the candidate grammars that were not accepted by the SUT. 

\replaced{We evaluated GrammarTailor on 14 grammar faults that developers fixed in real projects and on grammars produced by white-box, black-box, and LLM-based inference.
Its fault localization ranks the faulty rule within the top-3 for 10 of the 14 real-world faults, and its repairs handle every failing input for 10 of them, closing 73\% of the F1 gap to the developers' fixed grammars.
On inferred grammars, it tightens grammars that accept too much and loosens grammars that accept too little, and it recovers the conversations of protocol grammars in spite of a server that rejects few over-general inputs.
Used for grammar-based fuzzing, the repaired grammars move input acceptance and coverage toward those of the fixed grammars.}{
We evaluated GrammarTailor on a newly curated benchmark consisting of real-world faulty grammars, as well as grammars generated by machines through black-box, white-box, and LLM-based techniques.
This benchmark spans a variety of domains, from small programming and label languages, to state-of-the-art protocol grammars which mediate multi-party interactions.
Our new fault localization is accurate: faulty grammar rules are ranked top-1 in 40\% of the cases, and top-5 in 73\% of the cases. 
Our repairs are effective: GrammarTailor was able to fully repair 12/14 real world faulty grammars as well as most machine-inferred grammars, doing especially well on faults induced by LLM-based grammar inference.
This highlights the general applicability of grammar repair not only to fix different types of fault, but also be able to repair grammars from various sources and domains.}

\replaced{GrammarTailor thus helps keep the grammars of grammar-based testing correct, whether they were written by hand and fell behind the system they test, or produced by an inference tool.}{GrammarTailor can significantly reduce the burden of fixing or evolving grammars so that they can be best utilized for effective software testing.}
\added{Since time spent on repair costs no coverage within a fuzzing budget, GrammarTailor could also run inside a long-running grammar-based fuzzing campaign, adapting the grammar as testers supply new examples or automatically from the system's feedback; integrating it into such a campaign is promising future work.}

\section*{Acknowledgment}
This work is funded by the European Union (ERC S3, 101093186). Views and opinions expressed are however, those of the author(s) only and do not necessarily reflect those of the European Union or the European Research Council. Neither the European Union nor the granting authority can be held responsible for them.

\bibliographystyle{IEEEtran}
\bibliography{references}

\end{document}